\documentclass[%
 reprint,
 amsmath,amssymb,
 aps,
prb,
]{revtex4-2}

\usepackage{graphicx}
\usepackage{dcolumn}
\usepackage{bm}
\usepackage{hyperref}
\usepackage[normalem]{ulem}

\begin{document}
\preprint{APS/123-QED}

\title{Broadband transmission enhancement in periodic waveguides via mirror symmetry}
\author{E. Salemeh}
\email{elie.salemeh@univ-lemans.fr}

\author{S. Félix}
\author{V. Pagneux}

\affiliation{Laboratoire d'Acoustique de l'Université du Mans (LAUM), UMR 6613, Institut d'Acoustique - Graduate School (IA-GS), CNRS, Le Mans Université}

\date{\today}

\begin{abstract}
Placing a barrier at the center of a symmetric complex system can strongly enhance transmission compared with the transmission of the barrier alone, notably in double quantum dots and diffusive disordered waveguides. Here, we show that this effect also occurs with symmetrized finite periodic waveguides. Unlike the disordered case, where, in the long-length regime, transmission tends to vanish due to localization, the transmission enhancement with periodic wave\-guides persists even for long structures.
\end{abstract}

\maketitle
\section{\label{into}Introduction}

Multiple-wave interference in complex media can lead to remarkable transport effects when the scattering region has spatial symmetries. In such media, spatial symmetries can correlate families of scattering paths and thereby modify reflection and transmission beyond what is expected from standard diffusion or random-matrix descriptions \cite{Rotter2017RMP,Cao2022NatPhys}. This has motivated broad interest in wave systems with spatial symmetries, where symmetry can affect conductance fluctuations, transmission-eigenvalue statistics, and reflectionless scattering modes \cite{Baranger1996PRB,Gopar2006PRB,Kopp2008PRB,Bonnet2018PRS,Sweeney2020PRA,Ferise2022PRL}.

A particularly striking manifestation of these symmetry-induced interference effects is the enhancement of transmission through an opaque barrier placed at the center of a mirror-symmetric scattering system. In such a configuration, the transmission through the barrier placed in the mirror-symmetric medium can become much larger than the transmission of the barrier alone. This symmetry-induced transmission enhancement is broadband and nonresonant. 
 It was first predicted in the context of electron transport through symmetric double quantum dots separated by a barrier, where a large nonresonant conductance peak can occur \cite{Whitney2009PRL}. It was later demonstrated in volume-disordered diffusive waveguides, where an opaque barrier inserted between two mirror-symmetric disordered slabs exhibits a broadband transmission enhancement \cite{Cheron2019PRL,Davy2021APL}. Recent theoretical studies have further clarified this mechanism in disordered media with mirror symmetry \cite{Borcea2024PRS,Flegontov2025PRB}.

Because this enhancement is governed by a spatial symmetry, breaking this symmetry provides a direct way to perturb the underlying interference mechanism. The impact of such symmetry breaking has been studied in both quantum-dot systems and volume-disordered slabs, where imperfections, losses, or subwavelength defects can strongly modify the symmetry-induced transmission enhancement \cite{Whitney2009PRE1,Totaro2010JAP,Cheron2020PRB,Cheron2020SciRep}. More recently, this sensitivity has been exploited as a resource for through-barrier sensing in complex media \cite{Yuan2026OpticaOpen}. Related inverse-design strategies have also been proposed using mirror-symmetry properties \cite{Zhumabay2026LPR}. 

\begin{figure}[ht!]
\centering
\includegraphics[width=\linewidth]{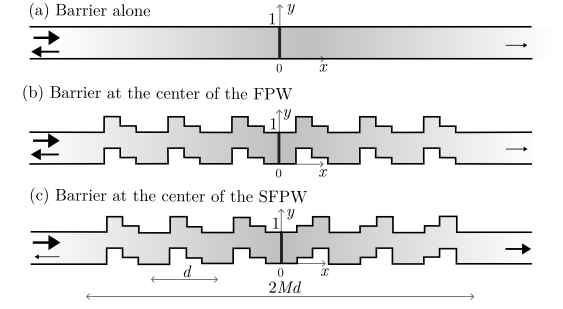}
\caption{Enhanced transmission when a barrier is placed at the center of the SFPW.
(a) Opaque barrier in a uniform waveguide.
(b) Same barrier placed at the center of the FPW, with period $d$ and $M$ unit cells on each side of the barrier.
(c) Same barrier placed at the center of the SFPW.}
\label{fig1}
\end{figure}

In this work, we show that symmetry-induced transmission enhancement is not restricted to the previously considered systems, but can also occur with periodic waveguides. 
We first investigate a waveguide with geometric inhomogeneity in which an opaque barrier is placed at the center of the structure. 
As sketched in Fig.~\ref{fig1}, we consider more precisely three configurations: (a) the reference case of a barrier in a uniform waveguide; (b) the barrier placed at the center of a finite periodic waveguide (FPW) of period $d$, containing $M$ unit cells on each side of the barrier; and (c) the corresponding symmetrized finite periodic waveguide (SFPW).
We show that mirror symmetry with periodic waveguides also leads to broadband transmission enhancement. Moreover, in contrast to long disordered systems, where localization eventually suppresses transmission, the transmission enhancement can persist for periodic waveguides in the long-length limit. We further support this analysis by considering another periodic system, namely a finite periodic chain of chaotic cavities, for which the same qualitative behavior is observed. Finally, to assess whether the long-length enhancement is specifically associated with periodicity, we study a symmetric aperiodic waveguide, for which the long-length enhancement disappears.

 \section{Symmetrized finite periodic waveguide}

Let us consider the finite $d$-periodic waveguides of unit width shown in Figs.~\ref{fig1}(b) and (c). We assume that the semi-infinite leads on the left ($x \leq -Md$) and on the right ($x \geq Md$) of the $2M$-cell scattering region support $N$ propagating modes. Denoting $\phi_n(y)$, $n=1,\ldots,N$, the associated transverse eigenfunctions, the solution of the wave equation
\begin{equation}
\label{eq:waveequation}
(\Delta + k^2)u(x,y)=0
\end{equation}
at both ends of the scattering region can be written as
\begin{equation}
\label{eq:solutionwaveequation_ends}
\begin{aligned}
u(-Md,y) &= \boldsymbol{\phi}^{\mathsf T}(y)\Big(\mathbf{a}^+(-Md)+\mathbf{a}^-(-Md)\Big) + u_\mathrm{l}^{(\mathrm e)}(y), 
\\
u(Md,y)  &= \boldsymbol{\phi}^{\mathsf T}(y)\Big(\mathbf{b}^+(Md)+\mathbf{b}^-(Md)\Big) + u_\mathrm{r}^{(\mathrm e)}(y),
\end{aligned}
\end{equation}
where $\boldsymbol{\phi}\equiv(\phi_n)$, $\mathbf{a}^+$ and $\mathbf{a}^-$ are the vectors of modal coefficients of the right- and left-going propagating waves in the left lead, respectively, while $\mathbf{b}^+$ and $\mathbf{b}^-$ are the corresponding right- and left-going modal coefficients in the right lead. The terms $u_\mathrm{l,r}^{(\mathrm e)}(y)$ denote the decaying evanescent fields.
In the following we consider an incident wave coming from the left lead ($x<-Md$), so there is no incoming propagating wave from the right, $\mathbf{b}^-(Md)=\mathbf{0}$, and the outgoing modal amplitudes satisfy
\begin{equation}
\label{eq:RTrelation}
\begin{aligned}
\mathbf{a}^-(-Md) &= \mathsf{R} \mathbf{a}^+(-Md), \\
\mathbf{b}^+(Md)  &= \mathsf{T} \mathbf{a}^+(-Md),
\end{aligned}
\end{equation}
where $\mathsf{R}$ and $\mathsf{T}$ are the reflection and transmission matrices, respectively.

The conductance $g$ characterizes the total transmission through the waveguide and is defined as
\begin{equation}
\label{eq:conductance}
g=\mathrm{tr}\!\left(\mathsf{T}\,\mathsf{T}^{\dagger}\right).
\end{equation}
Details of the calculation of $\mathsf{T}$ for the finite periodic waveguides are given in App.~\ref{CSPW}.

\begin{figure}[ht!]
\centering
\includegraphics[width=\linewidth]{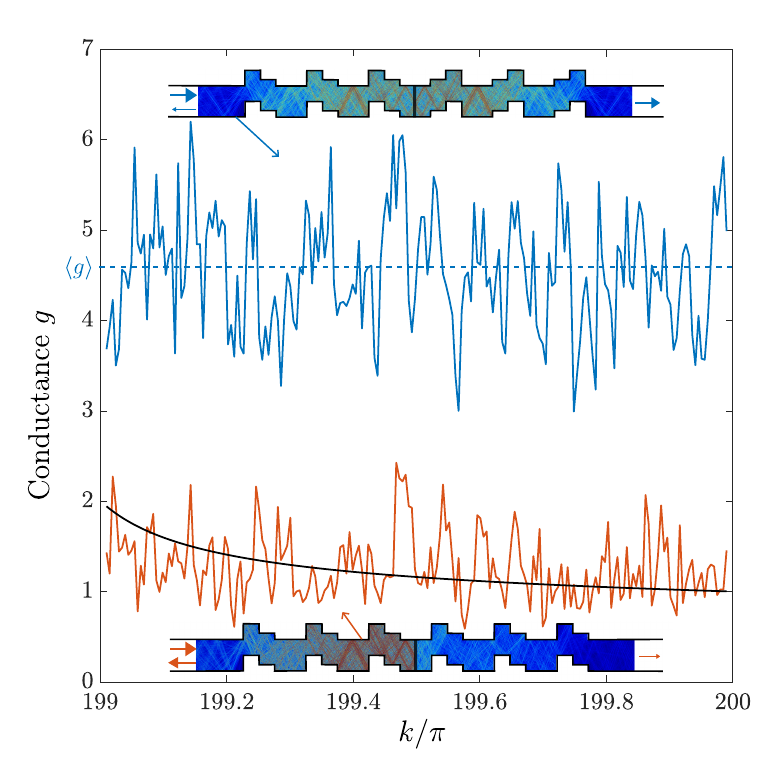}
\caption{Broadband enhanced transmission when the barrier is located at the center of the SFPW. The conductance spectrum is plotted over the frequency range $k/\pi \in ]199, 200[$ with $N = 200$. Three configurations are considered. Black solid line: barrier in a homogeneous waveguide of unit width. Red solid line: same barrier placed at the center of the FPW with period $d = 2$ and $M = 3$, where all section widths are unity. Blue solid line: same barrier placed at the center of the SFPW. The blue dashed line shows the mean conductance in this latter configuration. The fields displayed in the waveguides correspond to the modulus of the wavefield for an incident wave shaped to match the eigenvector associated with the maximum transmission eigenvalue, at frequency $k/\pi = 199.5$.}
\label{fig2}
\end{figure}

Let us first consider a uniform waveguide separated into two semi-infinite leads by the barrier, as sketched in Fig.~\ref{fig1}(a). The barrier conductance $g_b$ varies from $g_b=N$ in the transparent limit to $g_b=0$ in the completely opaque limit (see App.~\ref{barrier-model} for details of the barrier model). For the numerical result shown in Fig.~\ref{fig2}, the mean barrier conductance $\langle g_b\rangle=1.22$, where the mean is taken over the frequency range shown.
We then place the same barrier at the center of the FPW, as shown in Fig.~\ref{fig1}(b). In this non-symmetric configuration, the conductance of the periodic structure, while showing fluctuations, maintains a similar averaged value. By contrast, when the barrier is placed at the center of the SFPW, Fig.~\ref{fig1}(c), the transmission is enhanced over a broadband frequency range; the averaged conductance is approximately four times larger than that of the barrier alone.

\begin{figure}[ht!]
\centering
\includegraphics[width=0.93\linewidth]{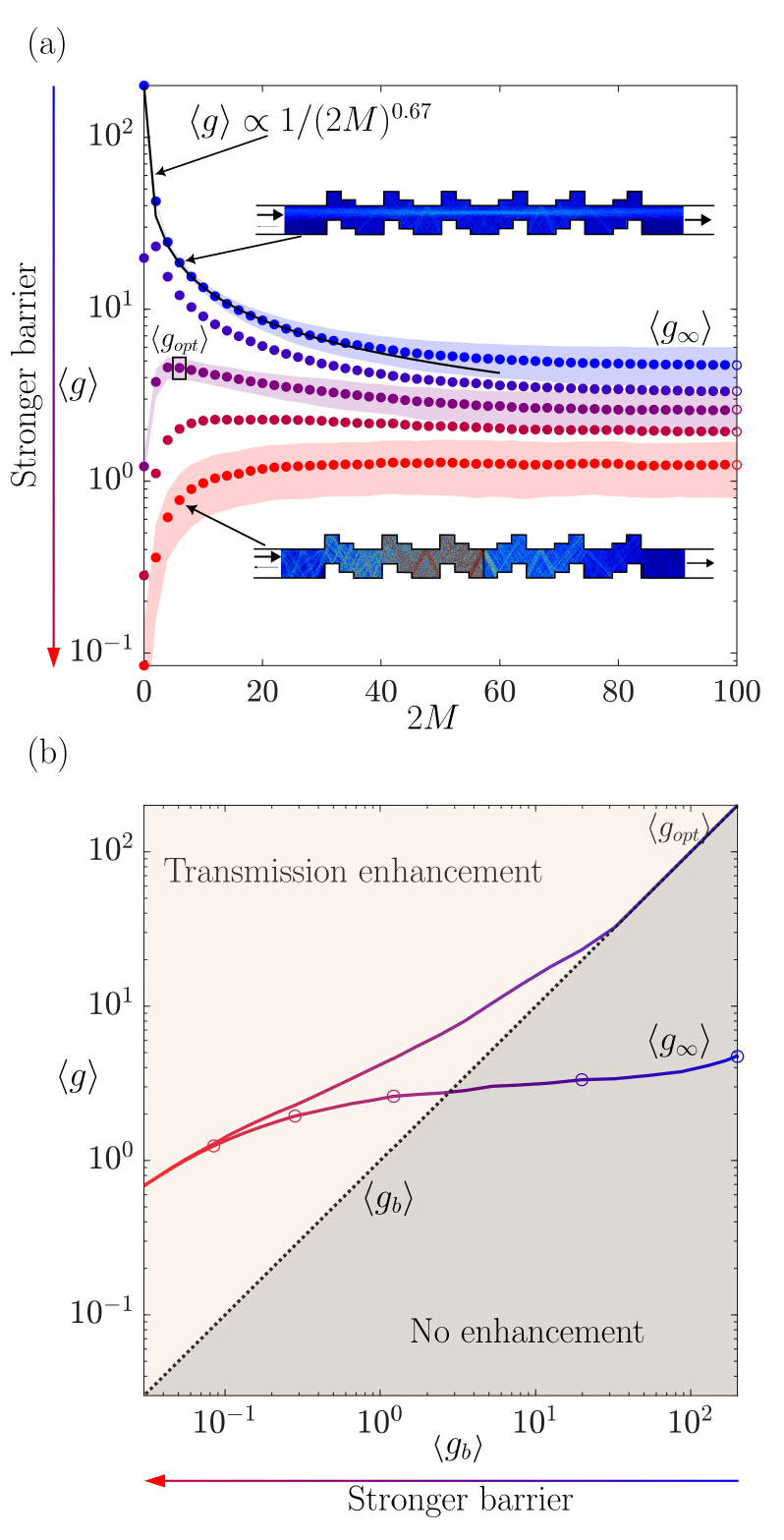}
\caption{(a) Averaged conductance $\langle g\rangle$ over $k/\pi \in ]199,200[$, with $N=200$, as a function of the number of unit cells $M$, for five barrier strengths characterized by $\langle g_b\rangle=200,\,19.86,\,1.22,\,0.28,$ and $0.08$. At $M=0$, the system consists of the barrier alone, so that $\langle g\rangle=\langle g_b\rangle$. The color-gradient arrow indicates increasing barrier strength. The black solid line shows a power-law fit for the transparent-barrier case, $\langle g\rangle \propto 1/(2M)^{0.67}$. Shaded areas indicate the variance around selected mean curves. The black rectangle marks the configuration considered in Fig.~\ref{fig2}. The waveguide insets show the modulus of the wavefield at $k/\pi=199.5$, for an incident wave matching the eigenvector associated with the largest transmission eigenvalue.
(b) Optimal conductance $\langle g_{\mathrm{opt}}\rangle$ and long-length conductance $\langle g_\infty\rangle$ as functions of the mean barrier conductance $\langle g_b\rangle$. Here, $\langle g_\infty\rangle$ is evaluated at $2M=100$, with the open circles indicating $\langle g(2M=100)\rangle$ for the same values of $\langle g_b\rangle$ considered in (a). The dashed line, $\langle g\rangle=\langle g_b\rangle$, provides the reference for transmission enhancement.}
\label{fig3}
\end{figure}

The result shown in Fig.~\ref{fig2} corresponds to a fixed number of unit cells and a fixed barrier strength. We now investigate how the enhancement depends on both the length of the periodic structure and the barrier strength. We therefore consider the evolution of the mean conductance $\langle g\rangle$ of the SFPW as a function of the number of unit cells $M$, for different barrier strengths characterized by the mean barrier conductance $\langle g_b\rangle$, as shown in Fig.~\ref{fig3}.

For $M=0$, the system reduces to the barrier alone, so that the averaged conductance is equal to $\langle g_b\rangle$. We first consider the transparent-barrier limit, for which $\langle g(M=0)\rangle=N=200$. In this case, the conductance initially decreases according to a power law,
\begin{equation}
\langle g\rangle \propto 1/(2M)^{\beta},
\label{EVg}
\end{equation}
with $\beta\simeq 0.67$. Since this decay is slower than the Ohmic law $\beta=1$, it can be interpreted as a superdiffusive transport regime~\cite{Purkayastha2021PRL}. For larger lengths, the conductance becomes independent of $M$ and tends to a constant value, denoted by $\langle g_\infty\rangle$. This behavior corresponds to the Bloch-ballistic regime of periodic waveguides, where the conductance is proportional to the mean number of propagating Bloch modes $\langle N_B\rangle$ ~\cite{Barra2010PRE, Barra2012PRE}. In the transparent-barrier case, we find $\langle g_\infty\rangle \simeq 0.5\langle N_B\rangle$.

When the barrier strength is increased from zero, transmission enhancement can occur even though the system does not exhibit Ohmic diffusive transport. Depending on the barrier strength, the enhancement can reach a maximum for an optimal number of unit cells $M$. We denote this maximum conductance by $\langle g_{\mathrm{opt}}\rangle$. For all barrier strengths, in the long-length limit, the conductance approaches a constant value $\langle g_\infty\rangle$. For sufficiently strong barriers, this long-length value remains larger than the conductance of the barrier alone, so that the transmission enhancement persists. This behavior contrasts with symmetric disordered waveguides with a central barrier, where the conductance vanishes due to localization~\cite{Cheron2019PRL}. With the SFPW, by contrast, the enhancement can survive in the long-length limit, where the conductance is governed by the barrier strength and the number of propagating Bloch modes.

Figure~\ref{fig3}(b) shows $\langle g_{\mathrm{opt}}\rangle$ and $\langle g_\infty\rangle$ (with $\langle g_{\mathrm{opt}}\rangle \geq$ $\langle g_\infty\rangle$ by definition) as functions of the mean barrier conductance $\langle g_b\rangle$. The dashed line represents the conductance of the barrier alone, so that values above this line correspond to transmission enhancement. An optimal enhancement, with $\langle g_{\mathrm{opt}}\rangle>\langle g_b\rangle$, is obtained for $\langle g_b\rangle\lesssim 20$. For stronger barriers, with $\langle g_b\rangle\lesssim 2$, the enhancement also persists in the long-length limit, with $\langle g_\infty\rangle>\langle g_b\rangle$. Moreover, the enhancement becomes more pronounced as $\langle g_b\rangle$ decreases, implying that stronger barriers lead to stronger transmission enhancement.

\section{Symmetrized finite periodic chain of chaotic cavities}

\begin{figure}[ht!]
\centering
\includegraphics[width=0.9\linewidth]{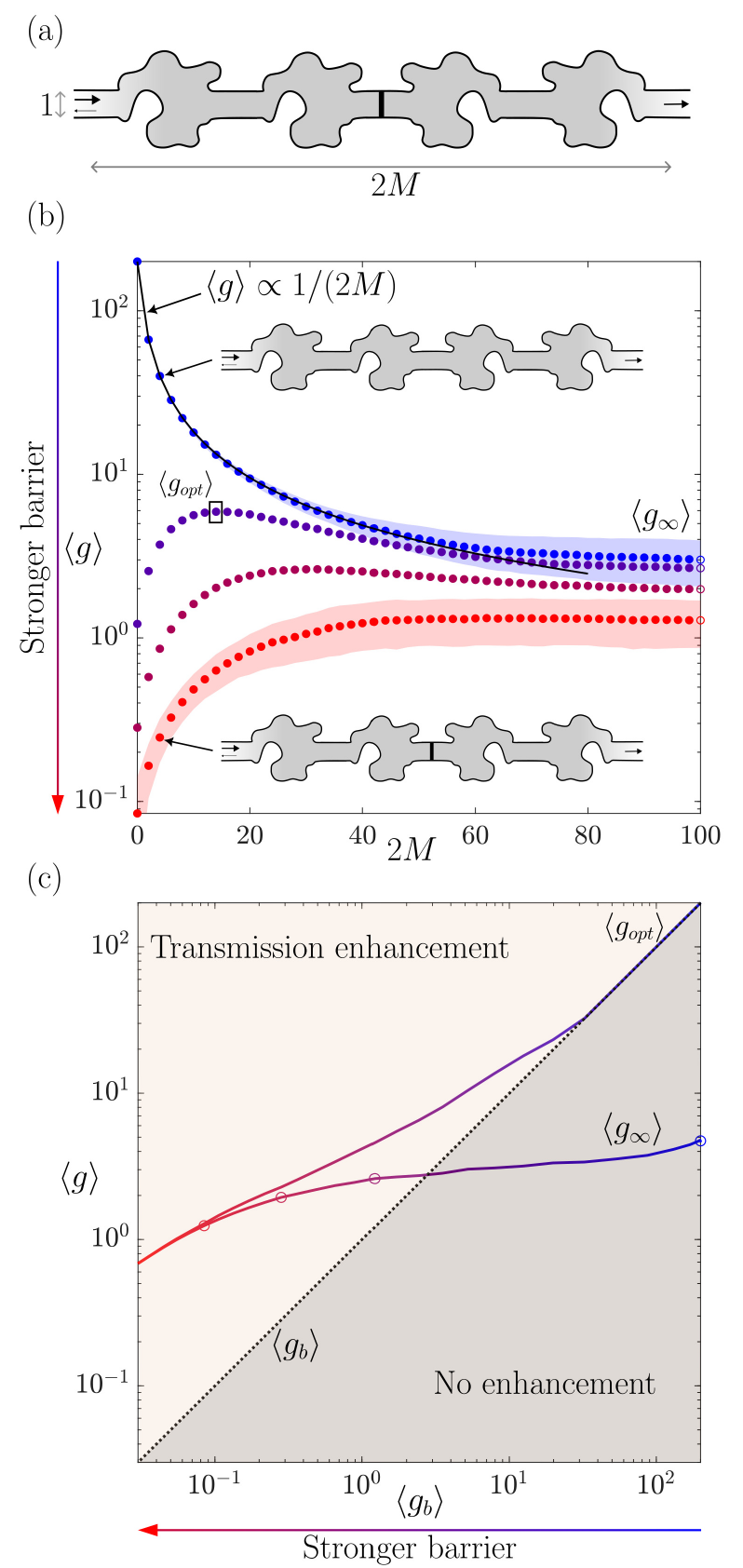}
\caption{(a) Schematic representation of a symmetrized finite periodic chain of chaotic cavities with a barrier placed at the symmetry center. The cavities are connected by unit-width leads supporting $N$ propagating modes.
(b) Averaged conductance $\langle g\rangle$ obtained from RMT simulations over 200 realizations, with $N=200$, as a function of the number of unit cells $M$, for four barrier strengths characterized by $\langle g_b\rangle=200,\,1.22,\,0.28,$ and $0.08$. At $M=0$, the system consists of the barrier alone, so that $\langle g\rangle=\langle g_b\rangle$. The color-gradient arrow indicates increasing barrier strength. The black solid line shows the Ohmic scaling, $\langle g\rangle \propto 1/(2M)$. Shaded areas indicate the variance around selected mean curves.
(c) Optimal conductance $\langle g_{\mathrm{opt}}\rangle$ and long-length conductance $\langle g_\infty\rangle$ as functions of the mean barrier conductance $\langle g_b\rangle$. Here, $\langle g_\infty\rangle$ is evaluated at $2M=100$, with the open circles indicating $\langle g(2M=100)\rangle$ for the same values of $\langle g_b\rangle$ considered in (b). The dashed line, $\langle g\rangle=\langle g_b\rangle$, provides the reference for transmission enhancement.}
\label{fig4}
\end{figure}

We now consider a different periodic system to further support the role of periodicity combined with global mirror symmetry in sustaining the enhancement in the long-length limit. The system consists of a symmetrized finite periodic chain of chaotic cavities modeled by Random Matrix Theory (RMT), with a barrier placed at the symmetry center of the chain, as sketched in Fig.~\ref{fig4}(a). The cavities are connected by straight leads of unit width supporting $N$ propagating modes.

The scattering matrix of each chaotic unit cell has dimension $2N\times 2N$ and is generated from the Circular Orthogonal Ensemble (COE)~\cite{Mezzadri2006}, which provides a standard statistical model for the scattering matrix of a chaotic cavity with time-reversal invariance~\cite{Haake2000Stockmann1999}. 

The results obtained for the finite periodic chain of chaotic cavities are shown in Figs.~\ref{fig4}(b,c). In the transparent-barrier case, the conductance exhibits the same overall evolution as in the SFPW: it first decreases with the number of unit cells and then reaches a length-independent long-length regime. Here, however, the initial decay follows the diffusive scaling $\langle g\rangle \propto 1/(2M)$, corresponding to the Ohmic law reported for periodic chains of chaotic cavities~\cite{Barra2012PRE}. For larger $M$, the conductance tends to the constant value $\langle g_\infty\rangle$, with $\langle g_\infty\rangle\simeq0.37\langle N_B\rangle$.

When the barrier strength starts to increase, transmission enhancement appears and can be optimized for a finite number of unit cells, as quantified by $\langle g_{\mathrm{opt}}\rangle$. For sufficiently strong barriers, the enhancement also persists in the long-length limit. Compared with the SFPW, $\langle g_{\mathrm{opt}}\rangle$ is reached at larger values of $M$ for the same barrier strength. Figure~\ref{fig4}(c) shows that $\langle g_{\mathrm{opt}}\rangle>\langle g_b\rangle$ for $\langle g_b\rangle\lesssim30$, while long-length enhancement, with $\langle g_\infty\rangle>\langle g_b\rangle$, occurs for $\langle g_b\rangle\lesssim2$. The enhancement also becomes more pronounced as $\langle g_b\rangle$ decreases, indicating that stronger barriers lead to stronger transmission enhancement.

\section{Symmetric aperiodic waveguide}

\begin{figure}[ht!]
\centering
\includegraphics[width=0.89\linewidth]{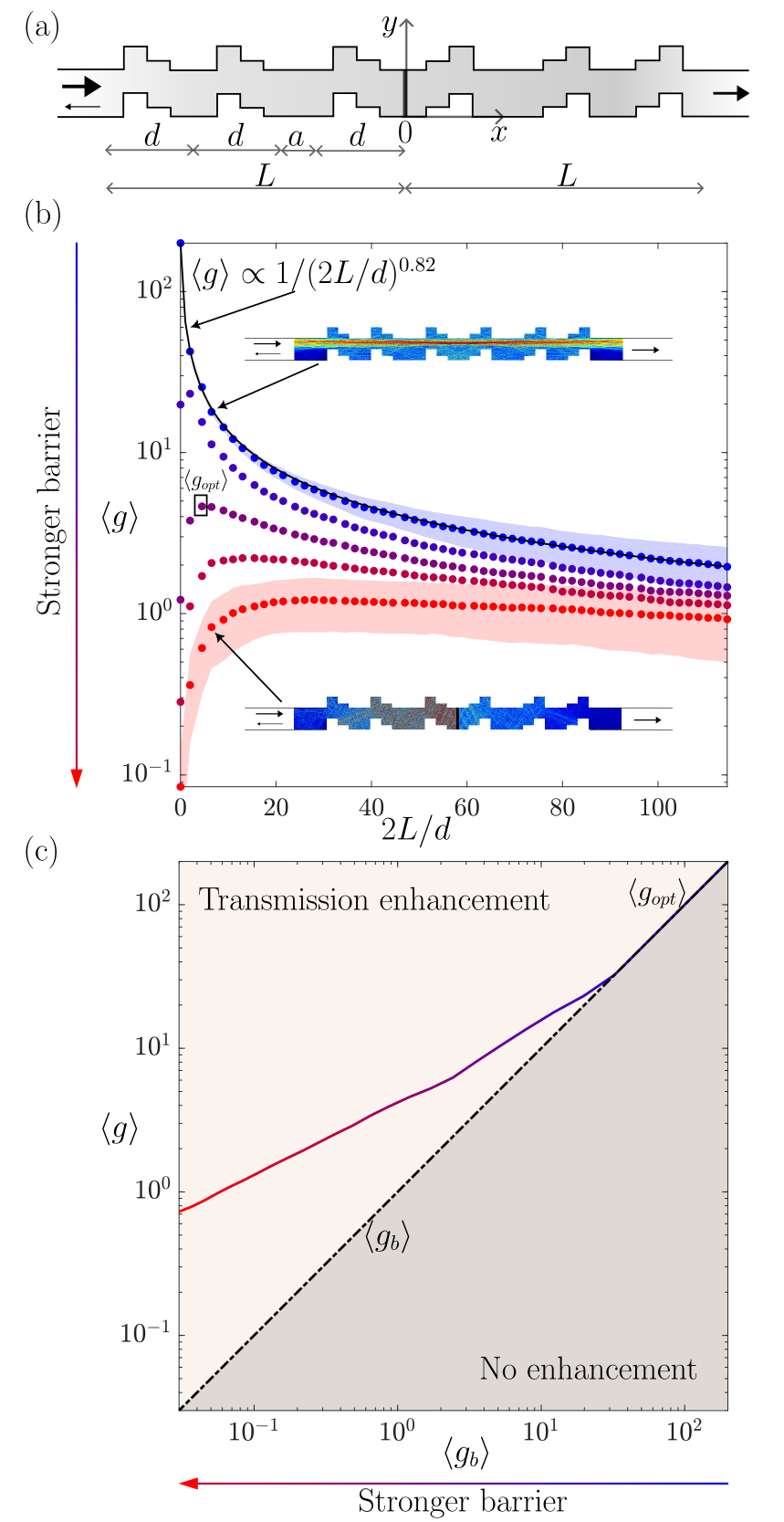}
\caption{Transmission enhancement does not persist in the long-length limit for the symmetric aperiodic waveguide.
(a) Schematic representation of the symmetric aperiodic waveguide with a barrier placed at the symmetry center. Each side contains $M$ series of unit cells, where the $m$th series consists of $m$ unit cells of length $d$, and consecutive series are separated by a distance $a$. The total length on each side of the barrier is $L=\sum_{m=1}^{M} md +(M-1)a$.
(b) Averaged conductance $\langle g\rangle$ over $k/\pi \in ]199,200[$, with $N=200$, as a function of the length $L$, for five barrier strengths characterized by $\langle g_b\rangle=200,\,19.86,\,1.22,\,0.28,$ and $0.08$. At $L=0$, the system consists of the barrier alone, so that $\langle g\rangle=\langle g_b\rangle$. The color-gradient arrow indicates increasing barrier strength. The black solid line shows a power-law fit for the transparent-barrier case, $\langle g\rangle \propto 1/(2L/d)^{0.82}$. Shaded areas indicate the variance around selected mean curves. The waveguide insets show the modulus of the wavefield at $k/\pi=199.5$, for an incident wave matching the eigenvector associated with the largest transmission eigenvalue.
(c) Optimal conductance $\langle g_{\mathrm{opt}}\rangle$ as a function of the mean barrier conductance $\langle g_b\rangle$. The dashed line, $\langle g\rangle=\langle g_b\rangle$, provides the reference for transmission enhancement.}
\label{fig5}
\end{figure}

To further examine the role of periodicity in the persistence of transmission enhancement at large lengths, we now consider a symmetric aperiodic waveguide, where the global mirror symmetry is preserved but the periodicity is removed. The geometry is shown in Fig.~\ref{fig5}(a). 
The system is formed by two mirror-symmetric arrangements, one on each side of the central barrier. Each side contains $M$ series, where the $m$th series consists of $m$ unit cells of length $d$, and consecutive series are separated by a distance $a$. Therefore, the total length on each side of the barrier is  $L=\sum_{m=1}^{M} md +(M-1)a$.

The results are shown in Fig.~\ref{fig5}(b,c). We first consider the transparent-barrier case. In contrast to the periodic configurations, the conductance does not tend to a length-independent value at large $L$. Instead, it keeps decreasing as the total length increases and follows the power-law fit, $\langle g\rangle \propto 1/(2L/d)^{0.82}$, consistent with a superdiffusive transport regime~\cite{Purkayastha2021PRL}. Thus, breaking the periodicity suppresses the long-length plateau observed in the periodic waveguides.

When the barrier strength starts to increase, transmission enhancement can be observed over a finite range of lengths, but the conductance eventually decreases as the length increases, with no long-length plateau. This behavior is similar to that observed in symmetric disordered waveguides~\cite{Cheron2019PRL}. Figure~\ref{fig5}(c) shows $\langle g_{\mathrm{opt}}\rangle$ as a function of the averaged barrier conductance $\langle g_b\rangle$. For instance, for $\langle g_b\rangle \simeq 20$, the optimal conductance remains larger than that of the barrier alone, $\langle g_{\mathrm{opt}}\rangle>\langle g_b\rangle$. As in the previous configurations, the enhancement becomes more pronounced for stronger barriers.

\section{Conclusion}

Symmetry-induced transmission enhancement can occur in waveguides with periodicity. The enhancement can reach an optimal value for a finite number of unit cells, even when the system does not exhibit Ohmic diffusive transport. For sufficiently strong barriers, the enhancement can also persist in the long-length limit, where the conductance approaches a finite value. This behavior contrasts with disordered systems, for which the conductance ultimately vanishes at large lengths due to localization. These results indicate that the persistence of transmission enhancement in the long-length limit is a specific feature of periodic systems combined with global mirror symmetry. This persistence at large length may be useful for the design of extended periodic systems, enabling robust transmission through barriers without requiring a specific optimal structure length.

\appendix

\section{Scattering matrix of the finite periodic waveguides}
\label{CSPW}

\begin{figure}[ht!]
	\centering
	\includegraphics[width=60mm]{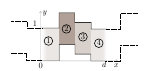}
\caption{Periodic unit cell used to construct the FPW and SFPW. The cell is decomposed
into four uniform sections, denoted by \textcircled{1},
\textcircled{2}, \textcircled{3}, and \textcircled{4}.}
	\label{figure6}
\end{figure}

We describe here the mode-matching method used to compute the total transmission matrices of the finite periodic waveguides shown in Figs.~\ref{fig1}(b) and (c), namely the FPW and the SFPW. The scattering matrix of the barrier is calculated separately in App.~\ref{barrier-model}. We first focus on the construction of the scattering matrix of one periodic unit cell, shown in Fig.~\ref{figure6}.

The unit cell is decomposed into four uniform waveguide sections, indexed by
$j=1,\ldots,4$. Their lengths are $l_j=[0.5,0.5,0.5,0.5]$. The lower and upper
walls are respectively $y_j^-=[0,0.5,0.25,0]$ and
$y_j^+=[1,1.5,1.25,1]$, so that the local height is $h_j=y_j^+-y_j^-$. In
each uniform section, the pressure field is expanded as
\begin{equation}
p_j(x,y)
=
\boldsymbol{\phi}_j^{\mathsf T}(y)
\left(
\mathbf a_j^+(x)+\mathbf a_j^-(x)
\right),
\label{eq:modal_expansion_cell}
\end{equation}
where $\mathbf a_j^+$ and $\mathbf a_j^-$ are the right- and left-going modal
amplitude vectors. For rigid walls, the transverse modes are
$\phi_{j,n}(y)=\sqrt{\epsilon_n/h_j}\cos[n\pi(y-y_j^-)/h_j]$, with
$\epsilon_0=1$ and $\epsilon_{n>0}=2$. The diagonal admittance matrix is
$\mathsf Y_j=\mathrm{diag}(Y_{j,n})$, with
$Y_{j,n}=i\sqrt{k^2-(n\pi/h_j)^2}$.

The propagation through section $j$ of length $l_j$ is described by the
diagonal matrix
\begin{equation}
\mathsf P_j=\exp(\mathsf Y_j l_j).
\end{equation}
Since a uniform section does not generate reflection, its scattering matrix is
\begin{equation}
\mathsf S_j=
\begin{pmatrix}
\mathsf 0 & \mathsf P_j\\
\mathsf P_j & \mathsf 0
\end{pmatrix}.
\label{eq:uniform_section_scattering}
\end{equation}

The scattering takes place at the discontinuities between two consecutive
sections. We detail the calculation of the junction matrix $\mathsf S_{12}$,
the other ones being obtained in the same way. Section \textcircled{1} extends
from $y=0$ to $y=1$, while section \textcircled{2} extends from $y=0.5$ to
$y=1.5$. To compute $\mathsf S_{12}$, the transition is decomposed into two
elementary junctions by introducing an auxiliary section $a$ extending from
$y=0$ to $y=1.5$. Thus, the transition
\textcircled{1}$\rightarrow$\textcircled{2} is written as
\textcircled{1}$\rightarrow a$ followed by $a\rightarrow$\textcircled{2}.

For the first elementary junction, the continuity of the field and of its
$x$-derivative gives
\begin{subequations}
\begin{align}
\mathbf a_1^+ + \mathbf a_1^-
&=
\mathsf F_{1a}
\left(
\mathbf a_a^+ + \mathbf a_a^-
\right),
\label{eq:cont_pressure_1a}
\\
\mathsf F_{1a}^{\mathsf T}\mathsf Y_1
\left(
\mathbf a_1^+ - \mathbf a_1^-
\right)
&=
\mathsf Y_a
\left(
\mathbf a_a^+ - \mathbf a_a^-
\right),
\label{eq:cont_velocity_1a}
\end{align}
\end{subequations}
where the mode-matching matrix is
\begin{equation}
\left(\mathsf F_{1a}\right)_{mn}
=
\int_0^1 \phi_{1,m}(y)\phi_{a,n}(y)\,dy .
\label{eq:F1a}
\end{equation}
Therefore,
\begin{equation}
\mathsf S_{1a}
=
\begin{pmatrix}
\mathsf I & -\mathsf F_{1a}\\
\mathsf F_{1a}^{\mathsf T}\mathsf Y_1 & \mathsf Y_a
\end{pmatrix}^{-1}
\begin{pmatrix}
-\mathsf I & \mathsf F_{1a}\\
\mathsf F_{1a}^{\mathsf T}\mathsf Y_1 & \mathsf Y_a
\end{pmatrix}.
\label{eq:S1a}
\end{equation}

The second elementary junction $a\rightarrow$\textcircled{2} is obtained in
the same way. The scattering matrix of the full transition between sections
\textcircled{1} and \textcircled{2} is then obtained by the Redheffer star
product \cite{Redheffer1959},
\begin{equation}
\mathsf S_{12}
=
\mathsf S_{1a}\star \mathsf S_{a2}.
\label{eq:S12}
\end{equation}
No propagation matrix is inserted between $\mathsf S_{1a}$ and
$\mathsf S_{a2}$, since the auxiliary section has zero longitudinal length and
is only introduced to decompose the transverse variation.

The matrices $\mathsf S_{23}$ and $\mathsf S_{34}$ are computed in the same
way. The scattering matrix of one unit cell is then
\begin{equation}
\mathsf S_{\mathrm{cell}}
=
\mathsf S_1\star \mathsf S_{12}\star \mathsf S_2\star \mathsf S_{23}
\star \mathsf S_3\star \mathsf S_{34}\star \mathsf S_4 .
\label{eq:Scell}
\end{equation}
The scattering matrix of a periodic part composed of $M$ identical cells is
obtained by repeating this product:
\begin{equation}
\mathsf S_L=
\underbrace{
\mathsf S_{\mathrm{cell}}\star
\mathsf S_{\mathrm{cell}}\star\cdots\star
\mathsf S_{\mathrm{cell}}
}_{M\ \mathrm{times}} .
\label{eq:SL}
\end{equation}

The two finite periodic configurations differ in the arrangement of the
periodic part on the right-hand side of the barrier. For the FPW, the same
periodic arrangement is used on both sides of the barrier, so that the total
scattering matrix is
\begin{equation}
\mathsf S_{\mathrm{FPW}}
=
\mathsf S_L\star \mathsf S_B\star \mathsf S_L .
\label{eq:SFPW}
\end{equation}
For the SFPW, the periodic part on the right-hand side is arranged
symmetrically with respect to the barrier. Denoting its scattering matrix by
$\mathsf S_R$, the total scattering matrix becomes
\begin{equation}
\mathsf S_{\mathrm{SFPW}}
=
\mathsf S_L\star \mathsf S_B\star \mathsf S_R .
\label{eq:SSFPW}
\end{equation}
Here, $\mathsf S_B$ denotes the scattering matrix of the central barrier.

In both cases, the total scattering matrix can be written in block form as
\begin{equation}
\mathsf S
=
\begin{pmatrix}
\mathsf R & \mathsf T'\\
\mathsf T & \mathsf R'
\end{pmatrix},
\label{eq:Stot_blocks}
\end{equation}
where $\mathsf R$ and $\mathsf R'$ are the reflection matrices for incidence
from the left and from the right, respectively, while $\mathsf T$ and
$\mathsf T'$ are the corresponding transmission matrices. The transmission
matrix used in the main text is therefore the block $\mathsf T$.

\section{Barrier model}
\label{barrier-model}

Let us consider the barrier alone, located at $x=0$ in an infinite waveguide
with rigid boundary conditions at $y=0$ and $y=1$, as shown in
Fig.~\ref{fig1}(a). The barrier is described by the interface conditions
\begin{equation}
\left\{
\begin{array}{l}
\left[\partial_x \psi(x)\right]_0 = 0, \\
\left[\psi(x)\right]_0 = \alpha \, \partial_x \psi(0),
\end{array}
\right.
\label{eqcont}
\end{equation}
where the jump of a function $f$ at $x=0$ is defined as
\begin{equation}
[f(x)]_0 = \lim_{h \to 0} \left[f(h)-f(-h)\right].
\end{equation}

Since $\alpha$ is assumed to be constant, the barrier does not couple
different transverse modes. For an incident mode $n$, the scattering
coefficients of the barrier are therefore obtained independently for each
mode. Using Eq.~\eqref{eqcont}, one finds
\begin{equation}
r_n = \frac{-i k_n \alpha}{2 - i k_n \alpha},
\qquad
t_n = \frac{2}{2 - i k_n \alpha},
\label{eq:rntn}
\end{equation}
where
\begin{equation}
k_n = \sqrt{k^2 - n^2\pi^2}
\label{eq:kn}
\end{equation}
is the longitudinal wavenumber of mode $n$.

The scattering matrix of the barrier is therefore diagonal in the transverse
modal basis and can be written as
\begin{equation}
\mathsf S_B
=
\begin{pmatrix}
\mathsf r & \mathsf t\\
\mathsf t & \mathsf r
\end{pmatrix},
\label{eq:SB_barrier}
\end{equation}
where $\mathsf r=\mathrm{diag}(r_n)$ and
$\mathsf t=\mathrm{diag}(t_n)$.

\begin{figure}[ht!]
	\centering
	\includegraphics[width=60mm]{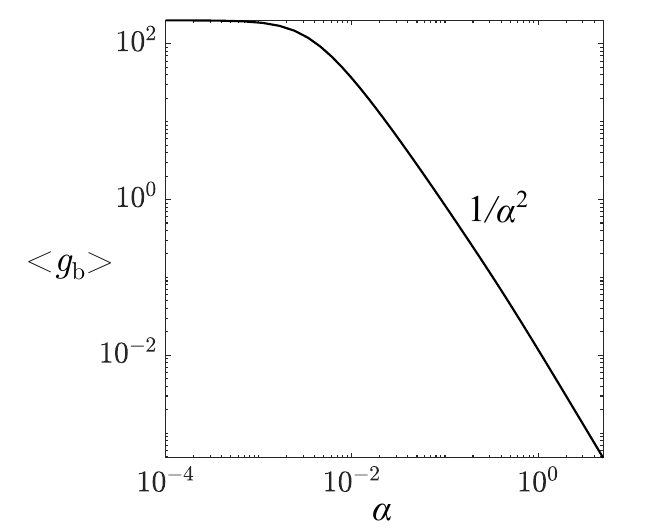}
	\caption{Averaged barrier conductance, $\langle g_b \rangle$, over the
        frequency interval $k/\pi \in ]199, 200[$, where $N =200$ modes are
        propagating, as a function of the barrier strength $\alpha$.}
	\label{figure7}
\end{figure}

The dimensionless conductance of the barrier is then given by
\begin{equation}
g_b = \sum_{n=0}^{N-1} |t_n|^2.
\label{eq:gb}
\end{equation}
As the positive real parameter $\alpha$ increases from zero to infinity, the
barrier changes from fully transparent to fully opaque. Accordingly, the
conductance varies from $g_b=N$ to $g_b=0$. For sufficiently large $\alpha$,
the barrier conductance decreases as $1/\alpha^2$, as shown in
Fig.~\ref{figure7}.


\begin{thebibliography}{99}

\bibitem{Rotter2017RMP}
S. Rotter and S. Gigan, ``Light fields in complex media: Mesoscopic scattering meets wave control,'' \emph{Rev. Mod. Phys.} \textbf{89}, 015005 (2017).

\bibitem{Cao2022NatPhys}
H. Cao, A. P. Mosk, and S. Rotter, ``Shaping the propagation of light in complex media,'' \emph{Nat. Phys.} \textbf{18}, 994 (2022).

\bibitem{Baranger1996PRB}
H. U. Baranger and P. A. Mello, ``Reflection symmetric ballistic microstructures: Quantum transport properties,'' \emph{Phys. Rev. B} \textbf{54}, R14297 (1996).

\bibitem{Gopar2006PRB}
V. A. Gopar, S. Rotter, and H. Schomerus, ``Transport in chaotic quantum dots: Effects of spatial symmetries which interchange the leads,'' \emph{Phys. Rev. B} \textbf{73}, 165308 (2006).

\bibitem{Kopp2008PRB}
M. Kopp, H. Schomerus, and S. Rotter, ``Staggered repulsion of transmission eigenvalues in symmetric open mesoscopic systems,'' \emph{Phys. Rev. B} \textbf{78}, 075312 (2008).

\bibitem{Bonnet2018PRS}
A.-S. Bonnet-Ben Dhia, L. Chesnel, and V. Pagneux, ``Trapped modes and reflectionless modes as eigenfunctions of the same spectral problem,'' \emph{Proc. R. Soc. A} \textbf{474}, 20180050 (2018).

\bibitem{Sweeney2020PRA}
W. R. Sweeney, C. W. Hsu, and A. D. Stone, ``Theory of reflectionless scattering modes,'' \emph{Phys. Rev. A} \textbf{102}, 063511 (2020).

\bibitem{Ferise2022PRL}
C. Ferise, P. del Hougne, S. F\'elix, V. Pagneux, and M. Davy, ``Exceptional points of PT-symmetric reflectionless states in complex scattering systems,'' \emph{Phys. Rev. Lett.} \textbf{128}, 203904 (2022).

\bibitem{Whitney2009PRL}
R. S. Whitney, P. Marconcini, and M. Macucci, ``Huge conductance peak caused by symmetry in double quantum dots,'' \emph{Phys. Rev. Lett.} \textbf{102}, 186802 (2009).

\bibitem{Cheron2019PRL}
\'E. Ch\'eron, S. F\'elix, and V. Pagneux, ``Broadband-enhanced transmission through symmetric diffusive slabs,'' \emph{Phys. Rev. Lett.} \textbf{122}, 125501 (2019).

\bibitem{Davy2021APL}
M. Davy, C. Ferise, \'E. Ch\'eron, S. F\'elix, and V. Pagneux, ``Experimental evidence of enhanced broadband transmission in disordered systems with mirror symmetry,'' \emph{Appl. Phys. Lett.} \textbf{119}, 141104 (2021).

\bibitem{Borcea2024PRS}
L. Borcea and J. Garnier, ``Enhanced wave transmission in random media with mirror symmetry,'' \emph{Proc. R. Soc. A} \textbf{480}, 20230503 (2024).

\bibitem{Flegontov2025PRB}
A. O. Flegontov and D. B. Rogozkin, ``Symmetry-induced enhancement of transmission through a disordered system,'' \emph{Phys. Rev. B} \textbf{111}, 174205 (2025).

\bibitem{Whitney2009PRE1}
R. S. Whitney, H. Schomerus, and M. Kopp, ``Semiclassical transport in nearly symmetric quantum dots. I. Symmetry breaking in the dot,'' \emph{Phys. Rev. E} \textbf{80}, 056209 (2009).

\bibitem{Totaro2010JAP}
M. Totaro, P. Marconcini, D. Logoteta, M. Macucci, and R. S. Whitney, ``Effect of imperfections on the tunneling enhancement phenomenon in symmetric double quantum dots,'' \emph{J. Appl. Phys.} \textbf{107}, 043708 (2010).

\bibitem{Cheron2020PRB}
\'E. Ch\'eron, S. F\'elix, and V. Pagneux, ``Broadband subwavelength sensitivity to symmetry defects of disordered slabs,'' \emph{Phys. Rev. B} \textbf{102}, 134201 (2020).

\bibitem{Cheron2020SciRep}
\'E. Ch\'eron, S. F\'elix, and V. Pagneux, ``Sensitivity to losses and defects of the symmetry-induced transmission enhancement through diffusive slabs,'' \emph{Sci. Rep.} \textbf{10}, 16635 (2020).

\bibitem{Yuan2026OpticaOpen}
S. S. A. Yuan, Z. Zhumabay, V. Asadchy, and P. del Hougne, ``Symmetry-empowered through-barrier sensing in complex media,'' \emph{Optica Open} (2026).

\bibitem{Zhumabay2026LPR}
Z. Zhumabay, C. Ferise, V. Pagneux, S. Rotter, and M. Davy, ``Inverse design of mirror-symmetric disordered systems for broadband perfect transmission,'' \emph{Laser Photonics Rev.}, e01055 (2026).

\bibitem{Purkayastha2021PRL} 
A.~Purkayastha, M.~Saha, and B.~K.~Agarwalla, ``Subdiffusive phases in open clean long-range systems,'' Phys. Rev. Lett. \textbf{127}, 240601 (2021).

\bibitem{Barra2010PRE}
F. Barra, J. D. Gaspard, and T. Gilbert, ``Number of propagating modes of a diffusive periodic waveguide in the semiclassical limit,'' Phys. Rev. E \textbf{81}, 066210 (2010).

\bibitem{Barra2012PRE}
F. Barra, V. Pagneux, and J. Zuniga, ``Diffusive transport of waves in a periodic waveguide,'' Phys. Rev. E \textbf{85}, 016209 (2012).

\bibitem{Mezzadri2006}
F. Mezzadri, ``How to generate random matrices from the classical compact groups,''
Notices Am. Math. Soc. \textbf{54}, 592--604 (2007).

\bibitem{Haake2000Stockmann1999} F. Haake, \textit{Quantum Signatures of Chaos} (Springer, Berlin, 2000); H.-J. St\"ockmann, \textit{Quantum Chaos: An Introduction} (Cambridge University Press, Cambridge, England, 1999).

\bibitem{Redheffer1959}
R.~Redheffer, ``Inequalities for a matrix Riccati equation,'' J. Math. Mech. \textbf{8}, 349--367 (1959).



\end{thebibliography}
\end{document}